\documentclass[letterpaper]{article} 
\usepackage{aaai2027}  
\usepackage[hyphens]{url}  
\usepackage{graphicx} 
\usepackage{natbib}  
\usepackage{caption} 
\usepackage{algorithm}
\usepackage{algorithmic}
\usepackage{amsmath}

\usepackage{newfloat}
\usepackage{listings}
\DeclareCaptionStyle{ruled}{labelfont=normalfont,labelsep=colon,strut=off} 
\floatstyle{ruled}
\newfloat{listing}{tb}{lst}{}
\floatname{listing}{Listing}

\usepackage{booktabs}

\usepackage{multirow}
\usepackage{fancyhdr}
\title{HyperGNN-RAG: Learning Hypergraph Retrieval via \\Higher-Order Message Passing}
\author{
    Ruoxiao Sun\textsuperscript{\rm 1}, Xiaobao Wang\textsuperscript{\rm 1}\corresponding, Zhiliang Xia\textsuperscript{\rm 1}, Bingdao Feng\textsuperscript{\rm 2}, Dongxiao He\textsuperscript{\rm 2}, Longbiao Wang\textsuperscript{\rm 1}
}
\affiliations{

    \textsuperscript{\rm 1}Tianjin Key Laboratory of Cognitive Computing and Application, School of Artificial Intelligence, Tianjin University\\
    \textsuperscript{\rm 2}School of Computer Science and Technology, Tianjin University\\
    
    \{rxiao\_sun, wangxiaobao, xiazhiliang, fengbingdao, hedongxiao, longbiao\_wang\}@tju.edu.cn

}

\begin{document}

\maketitle

\begin{abstract}
Graph-based retrieval-augmented generation (GraphRAG) has advanced multi-hop retrieval by exploiting structured knowledge to discover interconnected evidence. Hypergraph-based RAG further extends this paradigm by modeling higher-order semantic dependencies beyond pairwise graphs. However, existing hypergraph-based RAG methods primarily treat hypergraphs as static structural carriers rather than learnable retrieval spaces, making it difficult to distinguish which entities and hyperedges should participate in retrieval and how they should propagate information. Consequently, irrelevant information is propagated together with useful evidence, resulting in accumulated retrieval noise and weakened multi-hop evidence discovery. To address these challenges, we propose \textbf{HyperGNN-RAG}, a HyperGNN-based retrieval-augmented generation framework that learns hypergraph retrieval via multi-perspective higher-order message passing. HyperGNN-RAG jointly models entities and documents within a unified hypergraph space and employs a HyperGNN as the core retriever. By integrating query semantics, entity semantics, hyperedge semantics, and hypergraph topology into a learnable message passing process, it automatically identifies informative entities and hyperedges while learning higher-order propagation, thereby improving the separability between relevant evidence and retrieval noise. Extensive experiments on multiple multi-hop question answering benchmarks demonstrate that HyperGNN-RAG consistently outperforms state-of-the-art baselines in both retrieval and question answering.
\end{abstract}

\section{Introduction}

Retrieval-augmented generation (RAG)~\cite{Gao2023RetrievalAugmentedGF} mitigates hallucinations in large language models (LLMs) caused by delayed knowledge updates~\cite{chenghaozhu-etal-2025-llm}, insufficient domain coverage~\cite{wen2024perception}, and inadequate factual grounding~\cite{li2024citation} by retrieving query-relevant evidence from external knowledge bases and incorporating it into the generation context. 

By explicitly organizing entities and their relationships through graph structures, Graph-based RAG~\cite{10.1145/3777378} can exploit cross-document relational paths to expand and aggregate relevant evidence during retrieval, thereby providing LLMs with more structured contextual support and improving their ability to handle multi-hop knowledge reasoning tasks. However, an edge in a conventional graph typically connects only two nodes and therefore inherently represents only a binary relationship, making it difficult to fully preserve the multi-entity collaborative relationships that are prevalent in real-world knowledge. To overcome this limitation, hypergraph-based RAG~\cite{NEURIPS2025_df55ee6e,feng2026hyperrag} organizes knowledge as a hypergraph, in which a single hyperedge can simultaneously connect multiple related entities or knowledge units. This enables more natural modeling of multi-way semantic relationships and further enhances the retrieval and answer-generation capabilities of LLMs in complex knowledge reasoning scenarios.

\begin{figure}[htbp]
    \centering
    \includegraphics[width=0.47\textwidth]{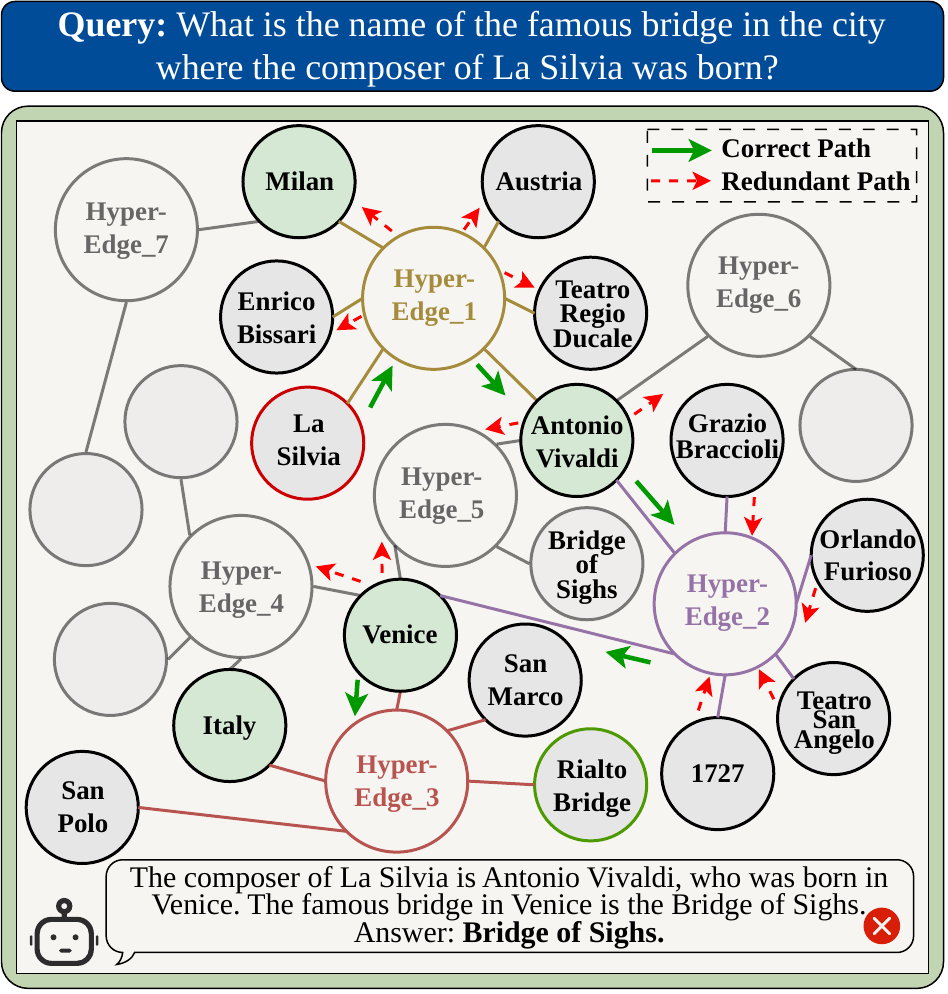}
    \caption{Existing Hypergraph-based RAG Limitations}
    \label{fig:motivation}
\end{figure}

Existing hypergraph-based RAG methods have demonstrated the potential of hypergraphs for modeling higher-order semantic relationships. However, they still largely treat hypergraphs as static structural carriers for candidate expansion and information diffusion, rather than learnable semantic reasoning spaces. As a result, the retrieval process is primarily driven by predefined incidence structures, while the semantic interactions among queries, entities, hyperedges, and topology remain largely underexplored. Consequently, existing methods are unable to distinguish the downstream retrieval value of different structural associations, causing both relevant and irrelevant information to be propagated indiscriminately. This results in accumulated retrieval noise and ultimately weakens multi-hop evidence discovery. As illustrated in Figure~\ref{fig:motivation}, after the query identifies the entity \textit{La Silvia} and its associated hyperedge \textit{HyperEdge\_1}, only \textit{Antonio Vivaldi} serves as the critical bridge entity for subsequent reasoning, whereas other connected entities such as \textit{Milan} and \textit{Austria} are irrelevant. Likewise, among the hyperedges connected to \textit{Venice}, only \textit{HyperEdge\_2} and \textit{HyperEdge\_3} contribute to answer discovery. Since existing methods cannot differentiate these associations during propagation, irrelevant entities and hyperedges are expanded together with useful evidence, introducing misleading distractors such as \textit{Bridge of Sighs} and ultimately leading to incorrect reasoning.

A natural solution is to formulate hypergraph retrieval as a learnable message passing process. Hypergraph neural networks (HyperGNNs)~\cite{BAI2021107637,Gao2023HGNN+,11435944} provide an effective paradigm by iteratively propagating and aggregating information over hypergraphs, enabling retrieval decisions to be learned automatically from query semantics, entity semantics, hyperedge semantics, and structural topology rather than relying on fixed propagation rules. However, adapting HyperGNNs to hypergraph retrieval raises two fundamental challenges. \textbf{First, \emph{what} should be propagated?} Effective retrieval requires automatically identifying which entities and hyperedges are truly beneficial for downstream reasoning while suppressing noisy structural associations, rather than propagating all connected information indiscriminately. \textbf{Second, \emph{how} should the selected information be propagated?} Unlike conventional graphs, hyperedges connect multiple entities with varying semantic importance and structural scales, making naive decomposition or simple aggregation inadequate for preserving higher-order semantics and prone to excessive information mixing. Therefore, designing an effective multi-perspective higher-order message passing mechanism remains a fundamental challenge for hypergraph-based RAG.

To address these challenges, we propose HyperGNN-RAG, a retrieval-augmented generation framework that learns hypergraph retrieval via multi-perspective higher-order message passing. Instead of relying on predefined structural diffusion, HyperGNN-RAG formulates retrieval as a learnable message passing process, where entities and documents are jointly modeled within a unified hypergraph space and a HyperGNN serves as the core retriever. To address the first challenge of \emph{what} should be propagated, HyperGNN-RAG jointly models query semantics, entity semantics, hyperedge semantics, and hypergraph topology, enabling the retriever to automatically identify informative entities and hyperedges while suppressing noisy structural associations. To address the second challenge of \emph{how} the selected information should be propagated, HyperGNN-RAG introduces a multi-perspective higher-order message passing mechanism that learns differentiated representations for entities and hyperedges throughout propagation, thereby preserving higher-order semantics and improving the separability between relevant evidence and retrieval noise. Furthermore, unlike retrieval methods that rely on multi-round LLM planning and revision, HyperGNN-RAG delegates retrieval decisions to a lightweight and trainable HyperGNN, substantially reducing retrieval cost while improving retrieval efficiency. The main contributions of this work are as follows:
\begin{itemize}
\item We identify a fundamental limitation of existing hypergraph-based RAG methods: they primarily treat hypergraphs as static structural carriers rather than learnable semantic reasoning spaces, making it difficult to determine what information should be propagated and how it should be propagated during retrieval.

\item We propose HyperGNN-RAG, a HyperGNN-based retrieval-augmented generation framework that learns what and how to propagate for hypergraph retrieval through multi-perspective higher-order message passing.

\item Extensive experiments on multiple multi-hop question answering benchmarks demonstrate that HyperGNN-RAG consistently outperforms state-of-the-art baselines in both retrieval and question answering performance while maintaining superior retrieval efficiency.
\end{itemize}

\section{Preliminaries}
Given a set of corpus \(\mathcal{C}=\{C_1,C_2,\cdots,C_m\}\), we construct a
hypergraph composed of nodes and hyperedges, which can be denoted as
\(\mathcal{HG}=\{(v,e_H)\mid v\in\mathcal{V},e_H\in\mathcal{E}_H\}\),
where \(m\) denotes the number of corpus documents, and \(\mathcal{V}\) and
\(\mathcal{E}_H\) denote the node set and hyperedge set, respectively. Each
hyperedge \(e_H\in\mathcal{E}_H\) connects two or more entities. Subsequently, given a query \(q\), a retriever utilizes the information in
\(q\) to retrieve the Top-\(K\) most relevant corpus documents over the
hypergraph, denoted as \(\mathcal{C}_r=\{C_1^r,C_2^r,\cdots,C_K^r\}\). The query
\(q\), the retrieved corpus documents \(\mathcal{C}_r\), and the relevant prompt
\(p\) are then fed into the LLM to generate the correct answer. The overall
process can be formalized as:
\begin{equation}
\begin{cases}
\mathcal{HG}=\mathrm{HKG_{cons}}(\mathcal{C})
\\
{\mathcal{C}}_r = \mathrm{Top}(f_{r}(q,\mathcal{HG}),K)
\\
\mathrm{Answer}=\mathrm{LLM}(q, {\mathcal{C}}_r,p)
\end{cases},
\end{equation}
where \(\mathrm{HKG_{cons}(\cdot)}\) denotes the hypergraph construction function, and \(f_{r}\) denotes the retriever.

\section{Methodology}

\begin{figure*}[h]
    \centering
    \includegraphics[width=0.9\textwidth]{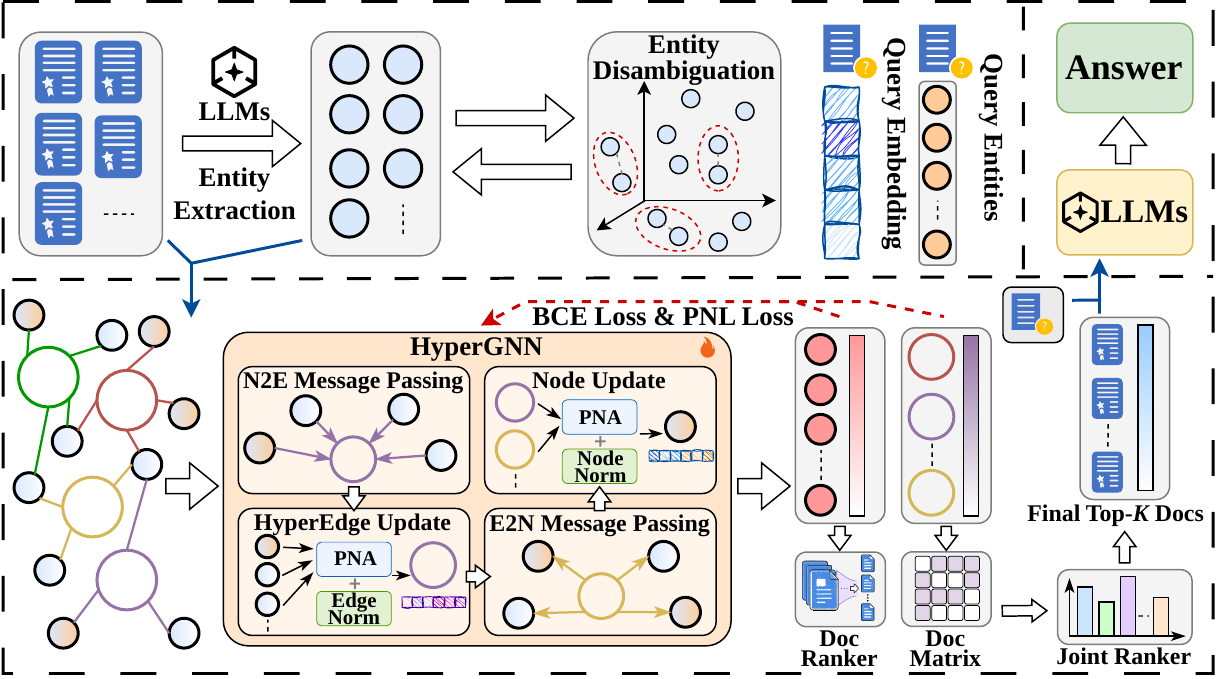}
    \caption{The Overall Framework of HyperGNN-RAG}
    \label{fig:framework}
\end{figure*}

HyperGNN-RAG extracts entities from the raw document corpus, constructs a hypergraph, and leverages hypergraph neural networks to retrieve relevant evidence documents, thereby establishing an effective and efficient hypergraph-based retrieval-augmented generation paradigm. As shown in Figure~\ref{fig:framework}, HyperGNN-RAG consists of three stages: hypergraph construction and data preprocessing, HyperGNN retrieval, and LLM answer generation.

\subsection{Hypergraph Construction and Data Preprocessing}
Given a document corpus set \(\mathcal{C}=\left\{C_1,C_2,\cdots,C_m\right\}\), we first employ existing Open Information Extraction (OpenIE) tools~\cite{angeli-etal-2015-leveraging,ijcai2022p793,pai-etal-2024-survey} to extract the entities contained in each individual document \(C_i\) and encode them into vector representations, thereby forming the initial entity set \(\mathcal{V}_{\mathrm{raw}}\). To alleviate the repeated extraction of the same entity caused by aliases, abbreviations, or variations in expression, and to ensure that semantically equivalent entities are mapped to the same node, we further apply entity disambiguation methods~\cite{gillick-etal-2019-learning,10.14778/3598581.3598594,yae2025leveraging} to process the entity set \(\mathcal{V}_\mathrm{raw}\). Specifically, we first compute the cosine similarity between entities for preliminary selection:
\begin{equation}
\mathrm{sim}\left(v_i,v_j\right)=\frac{\mathbf{z}_{i}\cdot\mathbf{z}_{j}}{\left|\mathbf{z}_{i}\right|\cdot\left|\mathbf{z}_{j}\right|},
\end{equation}
where \(\mathbf{z}_i\) and \(\mathbf{z}_j\) denote the vector representations of entities \(v_i\) and \(v_j\), respectively. If the similarity between two entities exceeds the threshold \(\Delta\), they are regarded as a candidate entity pair for disambiguation. Since a high semantic similarity does not necessarily indicate that two entities refer to the same object, to further ensure the reliability of the disambiguation results, we input each candidate entity pair into the LLM to determine whether the two entities share the same referent. This process can be formulated as:
\begin{equation}
y_{ij}=\text{LLM}_{\mathrm{dis}}\left(v_i,v_j\right) \quad  \text{if } \mathrm{sim}\left(v_i,v_j\right)>\Delta,
\end{equation}
where \(y_{ij}\in\left\{0,1\right\}\) denotes the output of the LLM. The two entities are considered to share the same semantic referent only when \(y_{ij}=1\).

After entity disambiguation, we use the disambiguated entity set \(\mathcal{V}\) as the node set of the hypergraph and model each original document \(C_i\) as a hyperedge, thereby constructing a knowledge hypergraph. If an entity \(v_j\) appears in document \(C_i\), a relation is established between them to explicitly capture the higher-order semantic relationships formed by the co-occurrence of multiple entities within the document. Meanwhile, we encode the query and hyperedges into vector representations, respectively, thereby providing a semantic representation basis for subsequent hypergraph message passing and evidence document retrieval.

\subsection{Hypergraph Neural Network Retrieval}
During the hypergraph neural network retrieval stage, HyperGNN-RAG consists of three steps: i) We perform named entity recognition (NER)~\cite{10.1007/s00521-024-09646-6, luo-etal-2025-dynamicner} on the query to identify relevant entities and encode them into vector representations, which are then mapped to their corresponding entities in the hypergraph entity set. ii) To fully exploit the higher-order knowledge in the hypergraph, we train a hypergraph neural network as the retriever. It jointly leverages the semantic information of the query, entities, and hyperedges, together with the topological information of the hypergraph, to determine which information should be continuously reinforced during propagation and which should be progressively attenuated, ultimately identifying the entities and hyperedges to be retrieved. iii) For the retrieved entities and hyperedges, we obtain their corresponding documents through a document ranker and a document indexing matrix, respectively, and then apply joint ranking to select the final evidence documents.

\subsubsection{Retrieval Initialization}
Given a query, we first employ an NER method to extract the query entities and encode both the extracted query entities and the complete query into vector representations. Subsequently, the extracted query entities are aligned with the entity nodes in the hypergraph. If a node whose name exactly matches that of a query entity exists in the hypergraph, a direct correspondence is established. Otherwise, we compute the semantic similarity between the query entity and the candidate entity nodes and select the entity with the highest similarity as its corresponding node. For each hypergraph node that can be successfully aligned with a query entity, we concatenate its entity representation with the semantic representation of the complete query to obtain its initial representation. For all other nodes that are not aligned with any query entity, only their own entity representations are used for initialization. The above process can be formulated as:
\begin{equation}
 \mathbf{h}^{(0)}_{v,i} =\begin{cases}
 [\mathbf{z}_i\parallel \mathbf{z}_q] , & \text{ if } v_i \in \mathcal{E}_{q}  \\
 [\mathbf{z}_i\parallel \mathbf{0}],  & \text{ otherwise } 
\end{cases},
\end{equation}
where \(\mathbf{h}_{v,i}^{(0)}\) denotes the initial feature of entity \(v_i\), \(\mathbf{z}_q\) denotes the vector representation of the complete query, \(\mathcal{E}_q\) denotes the set of entities contained in the query with \(\mathcal{E}_q\subset\mathcal{E}\), and \(\parallel\) denotes the vector concatenation operation. In this way, query semantics are explicitly injected into query-relevant nodes, thereby providing query-aware semantic signals for subsequent message passing over the hypergraph.

\subsubsection{Hypergraph Neural Network Retriever}
Hypergraph neural networks (HyperGNNs) have demonstrated strong capabilities in conventional hypergraph learning tasks~\cite{BAI2021107637,Gao2023HGNN+,11435944}. Similar to graph neural networks, HyperGNNs update entity representations through a message passing mechanism that iteratively aggregates information from neighboring nodes. In conventional hypergraph learning tasks, the final learning objective and the primary representations updated across layers are typically node features. Hyperedge features are generally treated as intermediate states. In retrieval tasks, however, hyperedges directly correspond to the original documents. Consequently, entity features and hyperedge features need to be jointly updated during propagation, enabling the effectiveness of the retrieved information to be assessed from both the node-level and hyperedge-level perspectives. Accordingly, the propagation process of hypergraph neural network retrieval can be expressed as:
\begin{equation}
\mathbf{H}_v^{(l)},\mathbf{H}_{e_H}^{(l)}=\mathrm{HyperGNN}_r (\mathcal{HG}, \mathbf{H}_v^{(0)},\mathbf{H}_{e_H}^{(0)}),
\end{equation}
where \(\mathbf{H}_v^{\left(0\right)}\) and \(\mathbf{H}_{e_H}^{\left(0\right)}\) denote the initial entity feature matrix and the initial hyperedge feature matrix, respectively, \({\rm \operatorname{HyperGNN}}_r(\cdot)\) denotes the hypergraph neural network retriever, \(\mathbf{H}_v^{\left(l\right)}\) and \(\mathbf{H}_{e_H}^{\left(l\right)}\) denote the updated entity feature matrix and hyperedge feature matrix obtained after \(l\) layers of message passing, respectively.

In the HyperGNN retriever, we divide the message passing process into two stages: node-to-hyperedge propagation and hyperedge-to-node propagation.

For node-to-hyperedge propagation, the representations of the nodes incident to a target hyperedge are first passed to that hyperedge as messages, and the received node messages are subsequently aggregated to update the hyperedge representation. Considering that different nodes contribute unequally to the retrieval process, we introduce an attention mechanism to adaptively compute the importance weight of each neighboring node with respect to the current hyperedge, thereby emphasizing more relevant node information. Furthermore, since a hyperedge has more complex semantic information, merely weighting node messages remains insufficient to characterize the semantic matching relationship between nodes and hyperedges. We therefore adopt an element-wise product operation~\cite{Yang2014EmbeddingEA} to construct node-to-hyperedge messages, allowing node representations to undergo dimension-wise matching and filtering under the semantic constraints imposed by the hyperedge. During message aggregation, to more comprehensively characterize the distributional properties of neighborhood messages, we employ Principal Neighbourhood Aggregation (PNA)~\cite{corso2020principal}, which integrates node information from different statistical perspectives through multiple aggregators. In addition, to enhance the influence of query-relevant hyperedges during propagation, we construct hyperedge weights according to the similarity between each hyperedge and the query and adjust them in a differentiated manner: the original weights are retained for the hyperedges ranked within the Top-\(K_s\) by similarity, whereas the weights of the remaining hyperedges are attenuated by a certain ratio to reduce the interference of weakly relevant hyperedges in information propagation. Meanwhile, to alleviate the bias introduced by differences in hyperedge degree, we further incorporate hyperedge degree normalization to rectify the aggregated representations. Finally, the aggregated node messages are fused with the previous layer hyperedge representation and the original hyperedge representation to obtain the updated hyperedge representation. The process can be formulated as:
\begin{equation}
\begin{aligned}
\mathbf{S}_{v,e_H}^{(l)}&= (\mathbf{a} _v^{(l)})^\top \mathbf{\Theta }_v^{(l)}\mathbf{h}_v^{(l)} +(\mathbf{a}_{e_H}^{(l)})^\top \mathbf{\Theta }_{e_H}^{(l)}\mathbf{h}_{e_H}^{(l)}\\
\alpha_{v,e_H}^{(l)}& =\mathrm{softmax}_{v\in \mathcal{N}(e_H) } (\sigma (\mathbf{S}_{v,e_H}^{(l)})) \\
\mathbf{\widetilde{H}}^{(l)}_{v}& = \mathrm{PNA}(\mathbf{D}_{e_H}^{-\frac{1}{2}} \mathbf{W} _q^{\frac{1}{2}}\alpha_{v,e_H}^{(l)} (\mathbf{H}_v^{(l)} \odot_\mathbf{A} \mathbf{H}_{e_H}^{(l)})) \\
\mathbf{H}_{e_H}^{(l+1)}& =\sigma(\mathbf{W}_{e_H}^{(l)}(\mathbf{H}_{e_H}^{(l)}\parallel \mathbf{\widetilde{H}}^{(l)}_{v}\parallel\mathbf{H}_{e_H}^{(0)})+\mathbf{c}_{e_H}^{(l)})
\end{aligned},
\end{equation}
where \(\alpha_{v,e_H}^{\left(l\right)}\) denotes the attention weight of node \(v\) with respect to hyperedge \(e_H\), \(\mathbf{\Theta}_v^{\left(l\right)}\) and \(\mathbf{\Theta}_{e_H}^{\left(l\right)}\) are the learnable projection matrices at the \(l\)-th layer, \(\mathbf{a}_v^{\left(l\right)}\) and \(\mathbf{a}_{e_H}^{\left(l\right)}\) are learnable attention vectors used to compute the attention scores, \(\mathbf{D}_{e_H}^{-\frac{1}{2}}\) denotes the hyperedge degree normalization matrix, \(\mathbf{W}_q^{\frac{1}{2}}\) denotes the hyperedge weight matrix, \(\mathbf{A}\) denotes the incidence matrix of the hypergraph, \(\odot_\mathbf{A}\) denotes the element-wise product operation constrained by the hypergraph structure, and \(\mathbf{W}_{e_H}^{(l)}\) and \(\mathbf{c}_{e_H}^{(l)}\) denote the learnable parameters used in the hyperedge representation update process.

For hyperedge-to-node propagation, the overall procedure is similar to that of the node-to-hyperedge stage. The key difference is that the propagation sources are the updated hyperedge representations, which have already integrated information from neighboring nodes, the original hyperedge semantics, and query-relevance weights. Therefore, element-wise multiplication is no longer employed at this stage. Instead, the updated hyperedge representations are directly passed as messages to their incident nodes. Specifically, we first compute attention weights over the set of hyperedges incident to each node to characterize the importance of different hyperedges in updating the target node representation. Subsequently, the messages from neighboring hyperedges are weighted and rectified by incorporating the query-relevance hyperedge weights and node degree normalization, and PNA is employed to integrate the hyperedge messages from multiple statistical perspectives. Finally, the node representation is updated. The process can be formulated as:
\begin{equation}
\begin{aligned}
\mathbf{S}_{e_H,v}^{(l)}&= (\mathbf{b}_{e_H}^{(l)})^\top \mathbf{\Phi }_{e_H}^{(l)}\mathbf{h}_{e_H}^{(l)} +(\mathbf{b} _v^{(l)})^\top \mathbf{\Phi}_v^{(l)}\mathbf{h}_v^{(l)}\\
\beta_{e_H,v}^{(l)}& =\mathrm{softmax}_{e_H\in \mathcal{N}(v) } (\sigma (\mathbf{S}_{e_H,v}^{(l)})) \\
\mathbf{\widetilde{H}}^{(l)}_{e_H}& = \mathrm{PNA}(\beta_{e_H,v}^{(l)}\mathbf{H}_{e_H}^{(l)} \mathbf{W}_q^{\frac{1}{2}}\mathbf{D}_v^{-\frac{1}{2}}) \\
\mathbf{H}_{v}^{(l+1)}& =\sigma (\mathbf{W}_{v}^{(l)}(\mathbf{H}_{v}^{(l)}\parallel \mathbf{\widetilde{H}}^{(l)}_{e_H}\parallel\mathbf{H}_{v}^{(0)})+\mathbf{c}_{v}^{(l)})
\end{aligned},
\end{equation}
where \(\beta_{e_H,v}^{\left(l\right)}\) denotes the attention weight of hyperedge \(e_H\) with respect to node \(v\), \(\mathbf{\Phi}_{e_H}^{\left(l\right)}\) and \(\mathbf{\Phi}_v^{\left(l\right)}\) are the learnable projection matrices at the \(l\)-th layer, \(\mathbf{b}_{e_H}^{\left(l\right)}\) and \(\mathbf{b}_v^{\left(l\right)}\) are learnable attention vectors used to compute the attention scores, \(\mathbf{D}_v^{-\frac{1}{2}}\) denotes the node degree normalization matrix, and \(\mathbf{W}_v^{\left(l\right)}\) and \(\mathbf{c}_v^{\left(l\right)}\) denote the learnable parameters used in the node representation update process.

\subsubsection{Training Process}
The objective of the HyperGNN retriever is to increase the predicted scores of relevant entities and hyperedges under a given query, thereby enabling the model to accurately identify evidence associated with the answer to the question. Since each entity or hyperedge can be regarded as either relevant or irrelevant in practical retrieval scenarios, we formulate the retrieval process as a binary classification problem and optimize the entity relevance prediction scores \(S_v\) and hyperedge relevance prediction scores \(S_{e_H}\) separately using the binary cross-entropy (BCE) loss:
\begin{equation}
\mathcal{L}_B^v=-\frac{1}{\left|\mathcal{V}^+\right|}\sum_{v_i\in\mathcal{V}^+}\mathrm{log}\left(S_{v_i}\right)-\frac{1}{\left|\mathcal{V}^-\right|}\sum_{v_j\in\mathcal{V}^-}\mathrm{log}\left(1-S_{v_j}\right),
\end{equation}

\begin{equation}
\begin{aligned}
\mathcal{L}_B^{e_H}
=&-\frac{1}{|\mathcal{E}_H^+|}
\sum_{{e_H}_i\in\mathcal{E}_H^+}
\mathrm{log}\left(S_{{e_H}_i}\right) \\
&-\frac{1}{|\mathcal{E}_H^-|}
\sum_{{e_H}_j\in\mathcal{E}_H^-}
\mathrm{log}\left(1-S_{{e_H}_j}\right),
\end{aligned}
\end{equation}
where \(\mathcal{V}^+\) and \(\mathcal{E}_H^+\) denote the target entities and target hyperedges that should be retrieved, respectively, whereas \(\mathcal{V}^-\) and \(\mathcal{E}_H^-\) denote the irrelevant entities and hyperedges that should not be retrieved.

However, in practical retrieval tasks, relevant entities and hyperedges typically account for only a very small proportion of the candidate set, resulting in a pronounced class imbalance during model training. In this setting, the BCE loss independently constrains the prediction of each entity or hyperedge in a pointwise manner. Consequently, the optimization process can be dominated by the large number of irrelevant candidates, causing the model to focus excessively on suppressing the scores of negative samples and potentially leading to vanishing gradients~\cite{10.1145/3637528.3671565}. To address this issue, we further introduce the Positive-normalized Listwise (PNL) Loss~\cite{10.1145/3583780.3614712}. Through listwise normalization, this loss encourages positive samples to receive a larger proportion of the normalized scores within the candidate distribution, thereby further enhancing the model's ability to distinguish between relevant and irrelevant samples:

\begin{equation}
\mathcal{L}_P^v=-\frac{1}{\left|\mathcal{V}^+\right|}\sum_{v_i\in\mathcal{V}^+}{\mathrm{log}\left(\frac{S_{v_i}}{\sum_{v_j\in\mathcal{V}} S_{v_j}}\right)},
\end{equation}

\begin{equation}
\mathcal{L}_P^{e_H}=-\frac{1}{|\mathcal{E}_H^+|}\sum_{{e_H}_i\in\mathcal{E}_H^+}{\mathrm{log}\left(\frac{S_{{e_H}_i}}{\sum_{{e_H}_j\in\mathcal{E}_H} S_{{e_H}_j}}\right)}.
\end{equation}
Finally, we combine the BCE losses and the Positive-normalized Listwise Losses for entities and hyperedges to construct the joint training loss:
\begin{equation}
\begin{aligned}
\mathcal{L}&=\lambda [\gamma \mathcal{L}_B^v+(1-\gamma )\mathcal{L}_B^{e_H}]\\&+(1-\lambda ) [\gamma \mathcal{L}_P^v+(1-\gamma )\mathcal{L}_P^{e_H}].
\end{aligned}
\end{equation}

\subsubsection{Joint Ranker}
After applying the HyperGNN retriever, we obtain the entity relevance prediction scores \(S_v\) and the hyperedge relevance prediction scores \(S_{e_H}\), respectively. For the entity relevance prediction scores, we further employ a document ranker to transform the entity-level predictions into document-level relevance scores. Specifically, we select the Top-\(K_v\) entities with the highest predicted relevance scores to form the retrieved entity set \(\mathcal{V}_r\). To mitigate the bias introduced by generic or frequently occurring entities during document ranking, we adopt an inverse frequency weighting strategy~\cite{luo2025gfmrag}, in which the contribution of each entity is adjusted according to its occurrence frequency in the document collection, namely, the entity weight is inversely proportional to its mention frequency.  Subsequently, we aggregate the weighted relevance scores of the entities contained in each document to obtain the entity-based document relevance score \(S_d^v\):
\begin{equation}
S_d^v=\sum_{v\in\mathcal{V}_r^d}{\frac{1}{\mathrm{freq}\left(v\right)}S_v},
\end{equation}
where \(\mathcal{V}_r^d\) denotes the set of retrieved entities contained in document \(d\), and \(\mathrm{freq}(\cdot)\) denotes the corresponding frequency-counting function.

For the hyperedge relevance prediction scores, each hyperedge in the hypergraph naturally corresponds to an original document. Therefore, we directly map the hyperedge-level relevance scores to the hyperedge-based document relevance scores \(S_d^{e_H}\) through the document indexing matrix. Finally, we combine the two document relevance scores to obtain the final relevance scores of the evidence documents:
\begin{equation}
S_d=(1-\zeta)S_d^v+\zeta S_d^{e_H}.
\end{equation}

\subsection{LLM Answer Generation}
After obtaining the joint document relevance scores \(S_d\), we rank the candidate documents according to their scores and select the Top-\(K_d\) documents with the highest scores to form the final retrieved document corpus. Subsequently, guided by the prompt \(p\), the original query \(q\) and the retrieved document corpus \(\mathcal{C}_r\) are jointly provided to the large language model as context to generate the final answer.

\section{Experiments}
We first introduce the experimental setup, including the datasets, evaluation metrics, baselines, and implementation details. We then systematically evaluate the performance of HyperGNN-RAG on multi-hop retrieval and QA tasks, followed by ablation studies and retrieval efficiency analysis.
\subsection{Experimental Setup}
\subsubsection{Datasets and Evaluation Metrics}
We randomly sample 1,000 instances from each of three widely used multi-hop QA datasets, namely HotpotQA~\cite{yang-etal-2018-hotpotqa}, 2WikiMultiHopQA (2Wiki)~\cite{ho-etal-2020-constructing}, and MuSiQue~\cite{trivedi-etal-2022-musique}, to evaluate the overall performance of HyperGNN-RAG. For multi-hop retrieval, we adopt Recall@2 and Recall@5 as evaluation metrics to measure the ability of the model to cover the ground-truth relevant evidence within the Top-\(2\) and Top-\(5\) retrieved results, respectively. For the final LLM QA performance, we employ Exact Match (EM) and F1 score to evaluate the exact correctness and token-level overlap of the generated answers, respectively.
\subsubsection{Baselines}
We compare HyperGNN-RAG with three categories of representative RAG methods: 1) NaiveRAG methods, including RAG (Contriever)~\cite{izacard2022unsupervised}, RAG (ColBERTv2)~\cite{santhanam-etal-2022-colbertv2}, and RAG (Jina\_emb)~\cite{gunther-etal-2023-jina}; 2) Graph-based RAG methods, including GraphRAG~\cite{Edge2024FromLT}, LightRAG~\cite{guo-etal-2025-lightrag}, G-Retriever~\cite{he2024gretriever}, RAPTOR~\cite{sarthi2024raptor}, SubgraphRAG~\cite{li2025simple}, HippoRAG~\cite{NEURIPS2024_6ddc001d}, HippoRAG2~\cite{gutierrez2025from}, and GFM-RAG~\cite{luo2025gfmrag}; and 3) Hypergraph-based RAG methods, including HyperGraphRAG~\cite{NEURIPS2025_df55ee6e}, HGRAG~\cite{10.1609/aaai.v40i39.40623}, and PRoH~\cite{zai2025proh}.
\subsubsection{Implementation Details}
During hypergraph construction and data preprocessing, we employ GPT-4o-mini~\cite{openai} as the OpenIE tool and use the all-mpnet-base-v2 model~\cite{SBERT} to obtain vector representations. The HyperGNN retriever consists of four HyperGNN layers, with the hidden dimension set to 128. During training, the learning rate is set to \(1\times10^{-4}\). The loss-function weighting coefficients \(\lambda\) and \(\gamma\) are set to 0.3 and 0.5, respectively, while the weight \(\zeta\) of the joint ranker is set to 0.5. \(K_s\), \(K_v\), and \(K_d\) are set to 100, 20, and 5, respectively. 
\subsection{Retrieval Performance}
We compare the retrieval performance of HyperGNN-RAG with different categories of baseline methods on three multi-hop QA datasets. As shown in Table~\ref{Table:Retrieval performance comparison}, HyperGNN-RAG achieves the best results on all three datasets, demonstrating its consistent retrieval performance advantages across different datasets. From a category-wise perspective, NaiveRAG methods exhibit relatively limited performance on 2Wiki and MuSiQue, indicating that relying solely on shallow semantic matching between queries and documents is insufficient to fully capture the cross-document evidence dependencies required for multi-hop question answering. In contrast, graph-based RAG methods generally perform better. However, methods such as GraphRAG and LightRAG do not consistently achieve superior performance across all datasets, suggesting that merely constructing graph structures is insufficient to ensure effective multi-hop retrieval. Similarly, although existing hypergraph-based RAG methods can represent higher-order relationships among multiple entities through hyperedges, their overall performance remains substantially lower than that of HyperGNN-RAG. This finding indicates that the key to higher-order structural modeling lies not only in introducing hypergraphs, but also in effectively exploiting the multi-perspective semantic and topological information of queries, entities, and hyperedges.

\begin{table}[t]
	\centering
    \setlength{\tabcolsep}{2.3pt}
	\begin{tabular}{ccccccc}
		\toprule
        \multirow{2}{*}{Method} & \multicolumn{2}{c}{HotpotQA} &  \multicolumn{2}{c}{2Wiki} &  \multicolumn{2}{c}{MuSiQue} 
        \\
        \cmidrule(lr){2-7}
		&R@2&R@5&R@2&R@5&R@2&R@5 \\ 
		\midrule
		RAG (Contriever)&56.9&74.7&43.7&55.1&35.0&47.1 \\
        RAG (ColBERTv2)&64.9&78.4&59.6&67.9&38.6&49.8 \\
        RAG (Jina\_emb)&67.6&82.4&59.8&69.0&41.2&55.9\\
        \cmidrule(lr){1-7}
        GraphRAG&58.3&76.6&61.6&77.3&35.4&49.3\\
        LightRAG&38.8&54.7&45.1&59.1&24.8&34.7 \\
        G-Retriever&53.3&65.5&60.8&67.8&38.8&45.1\\
        RAPTOR&58.1&71.2&46.3&53.8&35.7&45.3\\
        SubgraphRAG&61.5&73.0&70.7&85.5&42.1&49.3\\
        HippoRAG&59.0&76.2&71.5&89.5&41.0&52.1\\
        HippoRAG2&64.7&83.2&63.1&74.9&31.6&46.1\\
        GFM-RAG&\underline{78.3}&\underline{87.1}&\underline{90.9}&\underline{93.6}&\underline{49.1}&\underline{58.2}\\
        \cmidrule(lr){1-7}
        HyperGraphRAG&56.7&75.7&45.4&56.9&31.0&43.8\\
        HGRAG&60.5&77.1&47.8&57.4&37.0&50.4\\
        PRoH&55.9&60.3&57.6&59.6&37.4&41.2\\
        Ours&\textbf{86.9}&\textbf{94.1}&\textbf{91.6}&\textbf{95.2}&\textbf{53.7}&\textbf{66.2}\\
		\bottomrule
	\end{tabular}
    \caption{Retrieval performance comparison (\%)}
    \label{Table:Retrieval performance comparison}
\end{table}

\subsection{Question Answering Performance}
As shown in Table~\ref{Table:QA performance comparison}, HyperGNN-RAG achieves the best results across all EM and F1 metrics on HotpotQA, 2Wiki, and MuSiQue. From a category-wise perspective, the None setting without external retrieval performs the worst overall. Although NaiveRAG methods generally improve QA performance, their reliance on shallow semantic matching makes them highly sensitive to retriever quality. Graph-based RAG methods are generally more competitive, with GFM-RAG achieving the strongest baseline performance; however, the advantages of some graph-based methods are inconsistent, indicating that merely introducing graph structures is insufficient to ensure effective utilization of multi-hop evidence. Although existing hypergraph-based RAG methods can model higher-order relationships among multiple entities through hyperedges, their QA performance remains substantially lower than that of HyperGNN-RAG. In contrast, HyperGNN-RAG effectively translates more accurate multi-hop evidence retrieval into improved QA performance. By jointly modeling query semantics, entities, hyperedges, and hypergraph topology, it provides LLMs with more complete and relevant evidence contexts.
\begin{table}[t]
	\centering
    \setlength{\tabcolsep}{3.5pt}
	\begin{tabular}{ccccccc}
		\toprule  
        \multirow{2}{*}{Method} & \multicolumn{2}{c}{HotpotQA} &  \multicolumn{2}{c}{2Wiki} &  \multicolumn{2}{c}{MuSiQue} 
        \\
        \cmidrule(lr){2-7}
		&EM&F1&EM&F1&EM&F1 \\ 
		\midrule 
        None&31.5&40.9&29.2&32.0&11.0&18.4 \\
		RAG (Contriever)&49.6&62.1&42.3&46.1&22.4&30.3 \\
        RAG (ColBERTv2)&51.2&63.7&47.2&51.3&21.9&31.3 \\
        RAG (Jina\_emb)&51.5&64.2&51.1&54.8&27.6&36.5\\
        \cmidrule(lr){1-7}
        GraphRAG&35.3&54.6&28.3&46.9&13.4&29.5\\
        LightRAG&36.8&41.8&45.1&49.5&18.1&27.5 \\
        G-Retriever&41.4&53.4&33.5&39.6&23.6&34.3\\
        RAPTOR&50.6&64.7&39.7&48.4&27.7&39.2\\
        SubgraphRAG&44.5&57.0&62.7&69.0&25.1&35.7\\
        HippoRAG&46.3&60.0&59.4&67.3&24.0&25.9\\
        HippoRAG2&\underline{53.0}&\underline{67.5}&48.0&56.4&21.1&32.6\\
        GFM-RAG&51.6&66.9&\underline{68.1}&\underline{76.3}&\underline{29.1}&\underline{40.1}\\
        \cmidrule(lr){1-7}
        HyperGraphRAG&32.0&50.7&17.3&37.7&14.7&30.0\\
        HGRAG&49.5&64.3&37.0&44.1&27.5&39.4\\
        PRoH&50.6&63.5&51.9&57.0&22.7&34.1\\
        Ours&\textbf{61.1}&\textbf{75.5}&\textbf{72.1}&\textbf{78.2}&\textbf{35.1}&\textbf{44.0}\\
		\bottomrule  
	\end{tabular}
    \caption{Question answering performance comparison (\%)}
    \label{Table:QA performance comparison}
\end{table}
\subsection{Ablation Study}
\begin{figure}[t]
    \centering
    \includegraphics[width=0.475\textwidth]{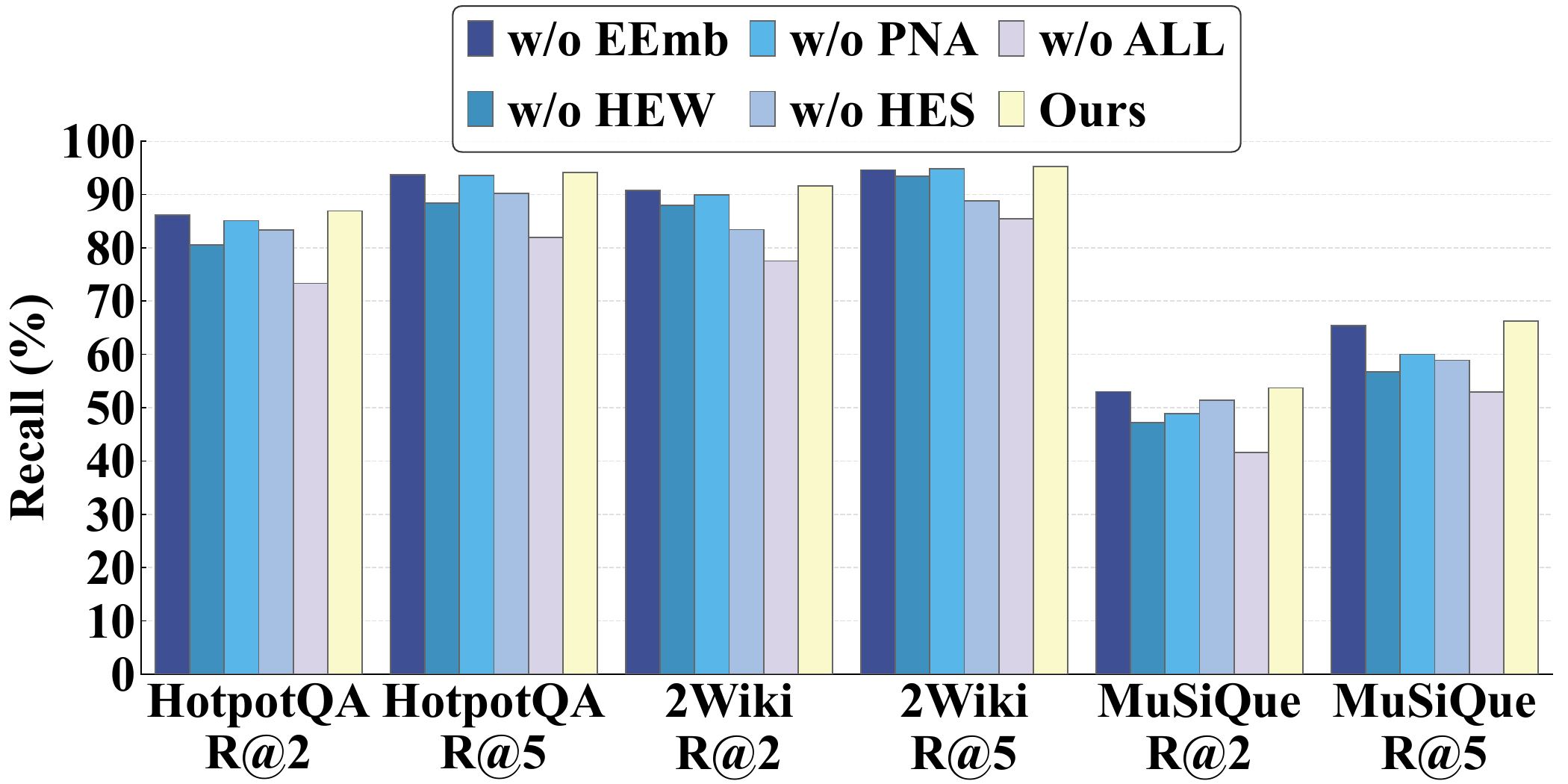}
    \caption{Results of the ablation experiments}
    \label{fig:ablation}
\end{figure}

We evaluate the effectiveness of each component by removing entity embeddings (EEmb), hyperedge weights (HEW), the PNA aggregation mechanism, and hyperedge scores (HES), respectively. As shown in Figure~\ref{fig:ablation}, the complete model achieves the best performance across all metrics on the three datasets. Removing EEmb results in only a slight performance degradation, indicating that entity semantic representations provide stable but relatively limited gains. Removing HEW leads to substantial performance drops on HotpotQA and MuSiQue, demonstrating that query-aware hyperedge weighting can effectively suppress the propagation of weakly relevant information. Removing PNA has a more pronounced impact on MuSiQue, suggesting that PNA facilitates the integration of propagated messages from multiple perspectives. After removing HES, both Recall@2 and Recall@5 decrease, confirming the importance of hyperedge-level training in identifying relevant document evidence. Furthermore, removing all components simultaneously causes substantial degradation across all metrics, indicating that these modules are complementary and that their combined effects effectively improve multi-hop retrieval performance.

\subsection{Retrieval Efficiency Analysis}
We evaluate the retrieval efficiency of HyperGNN-RAG on the same 1,000 test samples under the same experimental environment (12-core Intel Xeon Silver 4410Y CPUs and NVIDIA GeForce RTX 5090 GPUs), with the results shown in Table~\ref{Table:Retrieval efficiency comparison}. Although RAG (ColBERTv2) achieves the fastest speed, its performance is lower. In contrast, HyperGNN-RAG obtains the highest performance while maintaining the second-best efficiency, demonstrating a superior trade-off between efficiency and performance. In addition, PRoH requires repeated LLM invocations for query decomposition and planning during retrieval, incurring prohibitive time overhead and making it unsuitable for comparison.
\begin{table}[t]
	\centering
    \setlength{\tabcolsep}{2pt}
	\begin{tabular}{ccccccc}
		\toprule 
        \multirow{2}{*}{Method} & \multicolumn{2}{c}{HotpotQA} &  \multicolumn{2}{c}{2Wiki} &  \multicolumn{2}{c}{MuSiQue} 
        \\
        \cmidrule(lr){2-7}
		&T&R@5&T&R@5&T&R@5 \\ 
		\midrule 
		RAG (ColBERTv2)&\textbf{14.1}&78.4&\textbf{12.2}&67.9&\textbf{15.5}&49.8 \\
        LightRAG&165.1&54.7&169.1&59.1&174.0&34.7 \\
        HippoRAG2&213.6&83.2&171.6&74.9&104.1&46.1\\
        GFM-RAG&43.7&\underline{87.1}&27.0&\underline{93.6}&50.4&\underline{58.2}\\
        HyperGraphRAG&62.1&75.7&58.3&56.9&65.1&43.8\\        
        Ours&\underline{35.8}&\textbf{94.1}&\underline{21.2}&\textbf{95.2}&\underline{39.3}&\textbf{66.2}\\
		\bottomrule 
	\end{tabular}
    \caption{Retrieval efficiency comparison (s) / (\%)}
    \label{Table:Retrieval efficiency comparison}
\end{table}

\section{Conclusion}
In this paper, we propose HyperGNN-RAG, a HyperGNN-based retrieval-augmented generation framework that learns hypergraph retrieval via multi-perspective higher-order message passing. By jointly modeling query semantics, entity semantics, hyperedge semantics, and hypergraph topology, HyperGNN-RAG enables multi-perspective information selection and effective higher-order propagation for multi-hop retrieval. Extensive experiments on three multi-hop QA benchmarks demonstrate that HyperGNN-RAG consistently achieves state-of-the-art performance in both retrieval and question answering. More importantly, our results suggest that effective hypergraph retrieval should be learned rather than predefined, requiring the joint optimization of what information to propagate and how to propagate it. We hope this learnable retrieval paradigm will inspire future research on graph neural retrieval and retrieval over structured knowledge for large language models.

\section{Acknowledgments}
This work was supported by the National Natural Science Foundation of China (No. 62302333, 62422210, U23B2053) and the Emerging Frontiers Cultivation Program of Tianjin University Interdisciplinary Center.

\bibliography{aaai2027}


\end{document}